%% file: main.tex
\pdfoutput=1
\documentclass[acmsmall,nonacm]{acmart}

\usepackage{xspace}
\usepackage{booktabs}
\usepackage{tabularx}
\usepackage{multirow}
\usepackage{graphicx}
\usepackage{subcaption}
\usepackage{xcolor}
\usepackage{colortbl}
\usepackage{listings}
\usepackage{enumitem}
\usepackage{adjustbox}
\usepackage{pifont}
\usepackage{amsmath}
\input{macros}

\input{update/macros_update}
\begin{document}

\title{SpecDrill: Conformance Testing for QUIC Migration and Path Validation}

\author{Yining Tang}
\authornote{Both authors contributed equally to this research.}
\email{tangyn7@chinatelecom.cn}
\affiliation{\institution{China Telecom Research Institute}\city{Guangzhou}\country{China}}
\author{Tianle Chen}
\authornotemark[1]
\affiliation{}
\author{Jike Zhong}
\email{jikezhon@usc.edu}
\affiliation{\institution{University of Southern California}\city{Los Angeles}\state{California}\country{USA}}
\author{Huamin Jin}
\email{jinhm6@chinatelecom.cn}
\affiliation{\institution{China Telecom Research Institute}\city{Guangzhou}\country{China}}
\author{Shuai Wang}
\email{wangshuai8@chinatelecom.cn}
\affiliation{\institution{China Telecom Research Institute}\city{Guangzhou}\country{China}}
\renewcommand{\shortauthors}{Tang, Chen, et al.}

\input{update/sections/0_abstract}



\maketitle

\input{update/sections/1_intro}
\input{update/sections/2_background}
\input{update/sections/3_design}
\input{update/sections/4_bugs}
\input{update/sections/5_eval}
\input{update/sections/6_related}
\input{update/sections/7_conclusion}

\label{pg:endmain}

\bibliographystyle{ACM-Reference-Format}
\bibliography{refs}

\clearpage
\appendix
\label{pg:appstart}
\input{update/sections/A_appendix}

\label{pg:last}
\end{document}

%% file: macros.tex
\newcommand{\sys}{\textsc{SpecDrill}\xspace}
\newcommand{\shim}{\texttt{quic\_shim}\xspace}

\newcommand{\para}[1]{\smallskip\noindent\textbf{#1}\xspace}
\newcommand{\code}[1]{\texttt{\small #1}}
\newcommand{\best}[1]{\textbf{#1}}
\newcommand{\cmark}{\ding{51}}

\newcommand{\must}{\textsc{must}\xspace}
\newcommand{\mustnot}{\textsc{must not}\xspace}

\definecolor{OursRow}{HTML}{EAF2FB}
\definecolor{BaseRow}{HTML}{F4F4F4}
\definecolor{CodeKw}{HTML}{1F4E79}
\definecolor{CodeCm}{HTML}{6B6B6B}
\lstdefinestyle{witness}{
  basicstyle=\ttfamily\scriptsize, columns=fullflexible, keepspaces=true,
  breaklines=true, frame=tb, framerule=0.4pt, aboveskip=4pt, belowskip=2pt,
  keywordstyle=\color{CodeKw}, commentstyle=\color{CodeCm}\itshape, showstringspaces=false,
  escapeinside={(*@}{@*)}
}

%% file: update/sections/0_abstract.tex
\begin{abstract}A QUIC download can continue when a device switches from Wi-Fi to cellular. In practice, a transfer can still stall even when every packet is valid. Existing tests cover common network events but do not systematically vary when they occur during a connection. To check whether QUIC implementations follow the protocol as event timing changes, we introduce \sys. It is a conformance testing tool that runs the same tests on unmodified QUIC stacks without requiring code specific to each stack. Between unmodified endpoints, an unprivileged proxy that never decrypts applies a schedule: rules placing legal network events at chosen points of the exchange. We check each run against rules drawn from the RFCs. When a check raises an alert, we repeat the run to see whether the same issue occurs again. Across 13 production stacks, \sys yields 17 reproducible findings in 10 of them, each traced to a root cause in the source: deviations from \must-level requirements, liveness failures and congestion-control stalls. Four stacks exceed the anti-amplification limit at a client's new address, by up to 59.01\,KiB through a Linux kernel NAT. One NAT rebinding with no loss deadlocks Microsoft's MsQuic. Patches for 13 findings turn the witness runs on the same commit into completed or compliant ones. With these checks, even uniform random schedules rediscover findings, and templates written from RFC clauses rediscover 65.9\% more on the stacks they were written for. Legal packets at the wrong time are enough to break a production QUIC stack.
\end{abstract}

%% file: update/sections/1_intro.tex
\section{Introduction}
\label{sec:intro}
When a phone switches from Wi-Fi to cellular during a download, QUIC can keep the connection open by moving it to a new network path. The transfer can still stall even if every packet is valid. We ask whether the timing of ordinary network events can explain such failures.

 QUIC~\cite{rfc9000} carries HTTP/3, which 41.2\% of websites used in November 2026~\cite{w3techs2026usage}, and Internet-wide scans find 22 QUIC libraries~\cite{kempf2026quic}. Each combines loss recovery and congestion control~\cite{rfc9002}, an anti-amplification limit, path validation and Explicit Congestion Notification (ECN). RFC~9000 and RFC~9002 state what each must do, often as timers and byte budgets over several round trips.

\begin{figure}[t]
  \centering
  \includegraphics[width=\linewidth]{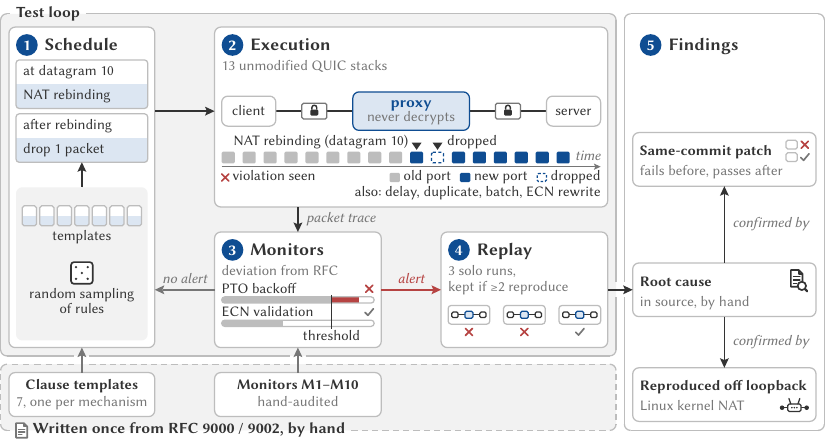}
  \caption{\textbf{Overview of \sys.} Schedules come from seven RFC-clause templates and random sampling~(1), a proxy applies each one between unmodified QUIC stacks~(2), monitors check the packet trace~(3), and an alert counts only if at least two of three solo replays reproduce it~(4). We trace each reproduced alert to a root cause in the source, test patches on the same commit and, for anti-amplification findings, replay the failure off loopback through a Linux kernel NAT~(5).}
  \Description{Block diagram. A grey test loop holds four numbered boxes. A schedule (1) has two rules, a NAT rebinding at datagram 10 and one dropped packet after it, fed by seven template chips and random sampling. An execution (2) shows a proxy that never decrypts between an unmodified client and server of 13 QUIC stacks, with a packet strip marking the rebinding and the dropped packet. Monitors (3) show two score bars, PTO backoff past a threshold and ECN validation below it, and send an alert to a replay (4) of three solo runs, two of which reproduce it, or, without an alert, the next schedule back to the schedule box. A dashed lane below, written once by hand from RFC 9000 and 9002, holds the clause templates and the monitors M1 to M10. A findings panel (5) links the root cause, found in the source by hand, to a same-commit patch that fails before and passes after and to an off-loopback replay through a Linux kernel NAT.}
  \label{fig:overview}
\end{figure}

QUIC stacks are among the most tested network software. Every day, the QUIC Interop Runner~\cite{seemann2020automating,sw-quic-interop-runner} runs each pair of participating implementations through a fixed list of scenarios, including packet loss and NAT rebinding, which moves the client's flow to a new port. It checks that the file arrives and, in some scenarios, properties of the packet capture. Other tools play one endpoint: formal-model testers check randomized legal sessions against a hand-written specification~\cite{mcmillan2019formal,rousseaux2024network}, and fuzzers and model learners judge a run by crashes, resource use or disagreement between implementations~\cite{wang2026identifying,jafarov2026q3fuzz,erinola2026breaking,ang2025automated}. Tools built on large language models (LLMs) vary message inputs and compare implementations with each other~\cite{mondal2026eywa,singha2026cornercase}. Searches over link conditions fixed before each run find settings where congestion control performs poorly or unfairly~\cite{ahmed2026advnet,ware2026improving,ray2022ccfuzz}, and proxies that forge or mutate packets attack transport stacks~\cite{jero2015leveraging,jero2018automated,luo2023bleem}. These tools leave one gap that is not systematically covered: legal network events placed at chosen moments of an encrypted exchange, with each run judged against what the RFCs require.

Failures in this space need only legal events at a particular moment, when two mechanisms of a stack interact over several round trips. Between two endpoints running Microsoft's MsQuic~\cite{sw-msquic}, one NAT rebinding at the right moment, with no loss, is enough: in most runs the download never finishes, and both endpoints stay silent until the run ends (Section~\ref{sec:example}).

Finding such bugs is hard for three reasons. (i)~The tester must act at precise moments of an encrypted exchange between unmodified binaries. (ii)~A stalled transfer or an exceeded byte budget causes no crash, so the \emph{test oracle}, which decides whether a run failed, must be derived from RFC requirements and remain silent on healthy runs. (iii)~Two runs with the same network events can differ, so a single failing run may be noise and must be confirmed by the oracle. To test whether QUIC implementations follow the protocol when the timing of network events changes, we introduce \sys. It is a conformance testing tool that runs the same tests on unmodified QUIC stacks without requiring code specific to each stack (Figure~\ref{fig:overview}). For (i), a \emph{schedule} (step~1) is a short list of \emph{rules}. Each rule matches datagrams and applies a network event, bounded to what a real path can do. A rule is reactive, unlike a fixed link trace: it can depend on what the connection has done so far, such as its $k$-th datagram. \sys first instantiates seven templates, each written by hand from one RFC clause, and then draws schedules at random from the schedule language. An unprivileged \emph{proxy} (step~2) applies the schedule between an unmodified client and server without decrypting or altering a QUIC packet. For (ii), ten \emph{monitors} (step~3) turn RFC requirements into timed properties over the packet trace. A monitor that fires on an \emph{execution}, one transfer under one schedule, raises an \emph{alert}. For (iii), \sys replays the schedule of every alert three times, with each replay running independently (step~4), and keeps the alert only if at least two replays reproduce it. The monitors and the replays are the oracle of \sys. We manually trace each reproduced alert to its root cause, test patches on the same commit and, for the anti-amplification limit, replay the failure through a Linux kernel NAT (step~5).

A reproduced alert becomes a \emph{finding} when we trace it to a root cause in the upstream source and it is a deviation from a normative RFC requirement, a liveness failure or a congestion-control stall. In a \emph{liveness failure}, the transfer does not complete or the connection is closed, although every packet was legal. In a \emph{congestion-control stall}, one lost handshake packet can make the transfer take seconds longer. In 10 of 13 production QUIC stacks (Table~\ref{tab:stacks}), \sys yields 17 findings (Section~\ref{sec:bugs}): 8 deviations from \must-level requirements, 7 liveness failures and 2 congestion-control stalls. Four stacks in three languages send more than three times what they received to a client's new address before validating it, by up to 59.01\,KiB through a Linux kernel NAT. Patches for 13 findings in 8 stacks, each compared against an unpatched build of the same commit, turn the witness runs into completed or compliant ones (Section~\ref{sec:bugs-patches}). Legal packets at the wrong time are enough to break a production QUIC stack.

With this oracle, even uniform random schedules rediscover findings (Section~\ref{sec:eval-search}). In 45\,s searches on the six \emph{original stacks}, which we tested first, they rediscover per seed 2.93 of the 8 findings such a search can detect, against 2 for the Interop Runner's ten standard scenarios under the same oracle. \sys's templates, written for these stacks, raise 2.93 to 4.87, 65.9\% more. Replay makes the monitors precise: on 1,200 executions of random schedules on these stacks, it raises precision, the share of alerts that are true, from 84.52\% to 100.0\% (Section~\ref{sec:eval-precision}).

We make three contributions:
\begin{itemize}[leftmargin=*,nosep]
\item We design \sys: a schedule language, an unprivileged proxy, ten monitors derived from RFC requirements and confirmation of every alert by replay. To our knowledge, \sys is the first tool that searches over reactive, RFC-legal network schedules and judges unmodified QUIC implementations with monitors derived from RFC requirements.
\item We report 17 findings in 10 of 13 production stacks with their root causes, same-commit patches for 13 of them, and the anti-amplification deviations confirmed through a Linux kernel NAT.
\item We compare schedule generators under this oracle: uniform random schedules already rediscover findings, templates written from RFC clauses find more on the stacks they were written for, and searching on from the templates with evolution or MAP-Elites~\cite{mouret2015illuminating} adds nothing within 45\,s. Replay makes the monitors precise.
\end{itemize}

%% file: update/sections/2_background.tex
\section{Background and Motivation}
\label{sec:background}

\subsection{QUIC Mechanisms Behind the Findings}
\label{sec:mechanisms}

Every finding in this paper involves one or more of five QUIC mechanisms from RFC~9000~\cite{rfc9000} and RFC~9002~\cite{rfc9002}. Each keeps a timer, a byte budget or a counter over several round trips.

\para{Probe timeout.}
A sender whose packet is not acknowledged within the probe timeout (PTO) sends one or two probe datagrams. On each expiry ``the PTO backoff \must be increased, resulting in the PTO period being set to twice its current value'' (RFC~9002, \S6.2.1).

\para{Anti-amplification limit.}
The anti-amplification limit keeps a small packet with a forged source address from drawing a large reply onto a victim. An endpoint ``\must limit the amount of data it sends to the unvalidated address to three times the amount of data received from that address'' (RFC~9000, \S8), during the handshake and again at each new peer address.

\para{Path validation.}
A server that accepts the client's new address after a NAT rebinding ``\must initiate path validation'' (RFC~9000, \S9.3): it sends a PATH\_CHALLENGE, and the client ``\must respond by echoing the data'' in a PATH\_RESPONSE (\S8.2.2). A timer that repeats an unanswered challenge \textsc{should} be set like the PTO timer, with its doubling, and ``\mustnot be more aggressive'' (\S9.4). When validation fails, the server ``\must revert to using the last validated peer address'' (\S9.3.2).

\para{ECN validation.}
A sender marks packets as ECN-capable in two bits of the IP header, which some routers clear~\cite{sander2023ecn}. Validation on a path fails when acknowledgments carry no ECN counts or count fewer ECN-capable and congestion-experienced (CE) marks than newly acknowledged marked packets (RFC~9000, \S13.4.2.1). ``If validation fails, then the endpoint \must disable ECN'' (\S13.4.2.2).

\para{Congestion control.}
A congestion controller limits the bytes a sender has in flight, and RFC~9002 (\S7) specifies one similar to NewReno but lets a sender choose another, such as CUBIC~\cite{rfc9438}. When a packet is lost, the sender ``\must exit slow start and enter a recovery period'' (\S7.3.1), so after one lost handshake packet, how fast a short transfer finishes depends on how the stack leaves that state.

\subsection{A Motivating Example}
\label{sec:example}

\begin{figure}[t]
  \centering
  \includegraphics[width=\linewidth]{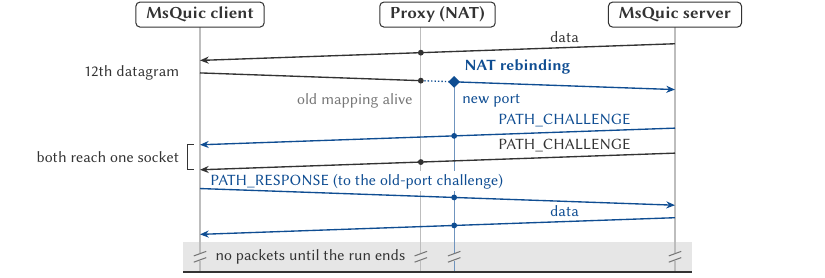}
  \caption{\textbf{One NAT rebinding deadlocks MsQuic.} In 6 of 10 runs, a rebinding at the client's 12th datagram leaves both endpoints silent until the run ends. Time runs down, not to scale, and the new port is blue.}
  \Description{Time-sequence diagram between an MsQuic client, the proxy acting as a NAT and an MsQuic server: a rebinding at the client's 12th datagram, two PATH\_CHALLENGE frames, one PATH\_RESPONSE, then no packets until the run ends.}
  \label{fig:example}
\end{figure}

Figure~\ref{fig:example} shows a failure triggered by a schedule with one rule, a NAT rebinding at the client's 12th datagram (Section~\ref{sec:cases} gives the cause). Both endpoints run MsQuic~\cite{sw-msquic} (main at aa31c3f), and the client downloads a 256\,KB file over HTTP/3 through the proxy, with a base delay of 25\,ms each way. Packets the server still sends to the old port are delivered: the old mapping stays alive.

MsQuic deadlocks in 6 of 10 runs, and 8 of 10 transfers complete when the rebinding comes at the client's 10th datagram instead. The Interop Runner's port-rebinding test~\cite{seemann2020automating,sw-quic-interop-runner} rebinds after 1\,s and then every 5\,s, and checks the file and that every PATH\_CHALLENGE is answered. \sys searches over the moment of the rebinding.

\subsection{What Existing Tools Cover}
\label{sec:existing}

\input{update/tables/compare}

In Table~\ref{tab:compare}, only \sys combines a position in the network, legal inputs, a searched reactive schedule, liveness checks (the transfer completes) and an oracle from RFC requirements that confirms every alert by replay.
The Interop Runner's amplification test (\code{amplificationlimit}) covers only the handshake and fails a server at 4$\times$, and its ECN test checks that acknowledgments carry ECN counts, not their validity~\cite{sw-quic-interop-runner}. The runner checks neither the limit on a new path nor PTO backoff.

%% file: update/tables/compare.tex
\begin{table}[t]
\caption{\textbf{Closest testing tools and \sys.} A tester replaces one endpoint or sits in the network between two implementations, a check in parentheses means in part, and a dash means no or not reported.}
\label{tab:compare}
\footnotesize
\setlength{\tabcolsep}{3pt}
\begin{tabularx}{\linewidth}{@{}l l c l >{\raggedright\arraybackslash}X l@{}}
\toprule
Tool & Acts as & Legal & Schedule & Oracle & Liveness \\
\midrule
Interop Runner~\cite{seemann2020automating,sw-quic-interop-runner} & network & (\cmark)$^{a}$ & fixed list$^{e}$ & file match, capture checks & test timeout \\
Ivy-QUIC~\cite{mcmillan2019formal} & endpoint & \cmark & -- & formal wire specification & no progress$^{d}$ \\
NSCT~\cite{rousseaux2024network} & endpoint & \cmark & fixed scenario & timed formal specification & early close \\
QUICtester~\cite{ang2025automated} & endpoint & -- & --$^{b}$ & learned-model differences & -- \\
MerCuriuzz~\cite{wang2026identifying} & endpoint & (\cmark) & --$^{b}$ & stacks disagree, resource use & resource exhaustion \\
QUIC-Attacker~\cite{erinola2026breaking} & endpoint & -- & -- & specification, stacks disagree & crash by exception \\
Bleem~\cite{luo2023bleem} & network & -- & -- & crashes, sanitizers & -- \\
\midrule
AdvNet$^{c}$~\cite{ahmed2026advnet} & network & \cmark & searched trace & relative performance & TCP stall \\
CC-Fuzz$^{c}$~\cite{ray2022ccfuzz} & network & \cmark & searched trace & throughput score & BBR stall \\
TCPwn$^{c}$~\cite{jero2018automated} & network & -- & reactive & throughput change & connection stall \\
SNAKE~\cite{jero2015leveraging} & network & -- & per protocol state & performance, resource use & -- \\
CCLab$^{c}$~\cite{chen2026cclab} & network & \cmark & learned, reactive & performance loss & -- \\
\midrule
\rowcolor{OursRow}
\sys & network & \cmark & searched, reactive & timed RFC monitors, replays & \cmark \\
\bottomrule
\end{tabularx}

\smallskip
\raggedright\scriptsize
Legal: an event the RFC anticipates from a path.
$^{a}$\,Except two corruption tests.
$^{b}$\,Only timing, loss, order of own inputs.
$^{c}$\,Congestion control: Linux (AdvNet), ns-3 (CC-Fuzz), five TCP stacks (TCPwn), Mahimahi~\cite{netravali2015mahimahi} (CCLab).
$^{d}$\,2 of 27 errors.
$^{e}$\,Including \texttt{amplificationlimit}, \texttt{ecn}, \texttt{rebind-port}, \texttt{rebind-addr}, \texttt{connectionmigration}, \texttt{handshakeloss} and \texttt{blackhole}.
\end{table}

%% file: update/sections/3_design.tex
\section{\sys Design}
\label{sec:design}

\subsection{Network Model and Schedule Language}
\label{sec:design-model}
\label{sec:design-language}

\input{update/tables/language}

\sys plays the network path between the endpoints and does only what a real path does. It can drop a datagram, delay it, duplicate it, or hold several datagrams and release them together (a \emph{batch}). It can rebind the client's port as a NAT does~\cite{rfc4787} and rewrite the ECN bits of the IP header~\cite{rfc3168}. After a rebinding, packets the server still sends to the old port are delivered (the old mapping stays alive) or dropped (the old mapping is gone). A later rebinding can also move the client back to its old port. \sys never modifies, forges or decrypts a QUIC packet: apart from the ECN bits and a NAT's port change, every byte an endpoint receives was sent by its peer. RFC~9000 anticipates each event. Forwarded packet copies look like a rebinding with the old mapping alive (\S9.3.3), and paths can rewrite ECN marks (\S13.4.2.1).

A \emph{schedule} is a JSON document: a base one-way delay, the default handling of the ECN bits in each direction, and a list of \emph{rules}. Each rule is a match, which selects datagrams, and an action, one of the six events above (Table~\ref{tab:language}). A match can name the QUIC packet type, readable in cleartext: Initial and Handshake packets carry the handshake, and 1-RTT packets carry application data. \sys clips a schedule to the bounds of Table~\ref{tab:language} before it runs. Listing~\ref{lst:witness} shows a schedule with one rule, and the example of Section~\ref{sec:example} is one rule like it.

\begin{lstlisting}[style=witness, float=t, caption={\textbf{An example schedule.} Its one rule is a NAT rebinding with the old mapping gone.}, label={lst:witness}]
{ "base_delay_ms": 25.0,                         (*@\color{CodeCm}\rmfamily\itshape 25 ms each way, a 50 ms RTT@*)
  "default_ecn_cs": -1, "default_ecn_sc": -1,    (*@\color{CodeCm}\rmfamily\itshape ECN bits pass through in both directions@*)
  "rules": [
    { "id": "r0", "dir": "C->S",
      "match": {"pkt_min": 8, "pkt_max": 8, "max_hits": 1, "after_rebind": false, "hdr_type": "1rtt"},
      "action": "nat_rebind", "old_port_mode": "drop", "rebind_port_slot": -1 } ] }
        (*@\color{CodeCm}\rmfamily\itshape at the client's 8th datagram, if it is a 1-RTT packet, move the client to a new port, with the old mapping gone@*)
\end{lstlisting}

Rules are \emph{reactive}: a rule can depend on what the connection has done so far, such as the $k$-th datagram of a direction, the first Handshake packet, or everything after the rebinding. An index range places an event at a count of datagrams, not at a wall-clock time.

\subsection{The Proxy}
\label{sec:design-proxy}

The proxy, \shim, is a user-space UDP relay on the loopback interface, in 556 lines of Go. It needs no root privilege, no network namespace and no Linux traffic control (\code{tc}), and it holds no keys. It reads only the cleartext header bits that any on-path device sees~\cite{rfc8999,rfc9312}. In QUIC version~1 they give the type of every packet, coalesced ones included (RFC~9000, \S17). QUIC packet numbers are encrypted, so a rule counts datagrams per direction. The proxy reads and writes ECN bits with the \code{IP\_RECVTOS} and \code{IP\_TOS} socket options. A rebinding opens a fresh UDP socket toward the server and keeps the old one forwarding or closes it. The proxy can hold several such sockets, so a later rebinding can switch back to the first one. Every datagram is recorded in the packet trace.

\subsection{Monitors}
\label{sec:design-monitors}

\input{update/tables/monitors}

A \emph{monitor} checks the packet trace and the outcome of a run. When a check fails, the monitor \emph{fires} and raises an \emph{alert}.
The ten monitors of Table~\ref{tab:monitors}, written and audited by hand, and the replays of Section~\ref{sec:design-replay} are the oracle of \sys. Nine monitors come from RFC text, and M10 reports a server crash. Some monitors check explicit RFC requirements. Others check \emph{liveness}: whether the transfer completes, or for M4 and M6, whether it completes within a time limit. We revised the \emph{initial monitors} to remove false positives. Table~\ref{tab:monitors} shows the \emph{revised monitors}, which every result uses, and Section~\ref{sec:eval} compares the two versions on the same executions.

\para{A worked example.}
For the anti-amplification limit in a handshake without Retry (an optional address check; M5, RFC~9000 \S8.1), let $S(t)$ and $C(t)$ be the bytes that the server has sent and received by time $t$, and $t_v$ the arrival time of the first client Handshake or 1-RTT packet. Written as a timed property in the style of metric temporal logic~\cite{koymans1990specifying,maler2004monitoring}, M5 is
\begin{equation}
\label{eq:m5}
\mathbf{G}_{[0,\,t_v)}\bigl(S(t) \le \max(3.05\,C(t),\; 3\,C(t) + 64)\bigr),
\end{equation}
where $\mathbf{G}_{I}$ reads ``at every time in the interval $I$'', and the factor 3.05 and the 64 bytes are slack.

\para{Monitor scope.}
Each liveness monitor applies only to the schedules that Table~\ref{tab:monitors} names. The limits of M4 and M6 scale with the stack's \emph{clean transfer time}, that of a \emph{clean execution} with no rule. M1 ignores schedules with a NAT rebinding, which M8 and M9 cover, and the silence after a completed transfer. M6 stays silent when another rule sets a CE mark or adds delay, and M6 to M8 stay silent when losses hold the server at the anti-amplification limit, which makes the stall legal.

\subsection{Confirmation by Replay}
\label{sec:design-replay}

The endpoints are real processes, so two executions of one schedule can differ, and a single alert can be noise. \sys therefore replays the schedule of every alert three times, each replay running alone with a 15\,s limit, and an alert that recurs in at least two of the three replays is a \emph{reproduced alert}. We call its schedule a \emph{witness}: a JSON file like Listing~\ref{lst:witness} that a maintainer can read and replay against a patched build. Section~\ref{sec:bugs} gives the rule by which a reproduced alert becomes a finding. A failure of the server can also come from the client that drives it. Replaying a server finding with a client from a second QUIC implementation (Section~\ref{sec:bugs}) checks that it is not an artefact of the first.

\subsection{Schedule Generation}
\label{sec:design-search}

The default generator of \sys is \emph{templates + random}. We wrote seven templates by hand, each from the RFC clause behind one monitor. A template is a schedule shape aimed at that clause, and instantiating it draws its open parameters at random within the bounds of Table~\ref{tab:language}.
A \emph{run} searches one stack for 45\,s of wall-clock time: its first seven schedules instantiate the templates, and every later schedule is drawn uniformly at random from the schedule language. Executions run in parallel on an asynchronous worker pool, each stopped after 8\,s.

Section~\ref{sec:eval} compares this default with generators without templates and with two variants that search beyond them. \emph{Templates + evolution} starts from the same seven schedules and evolves them, mutating their rules within the bounds, with a pass/fail fitness. \emph{Templates + MAP-Elites} also starts from them and runs MAP-Elites~\cite{mouret2015illuminating}, which keeps the best schedule for each cell of a grid of behaviour features and mutates them, with a \emph{robustness score} as fitness. Each monitor returns this score, which grows as an execution nears and passes its threshold, in milliseconds of silence or transfer time, bytes over a budget or the share of packets still marked ECT, after robustness semantics for temporal logic~\cite{fainekos2009robustness,donze2010robust}.

\subsection{Validating Findings}
\label{sec:design-validation}

Two further checks test findings beyond the replays. First, for every finding we patch, we build the stack twice from the same commit, with and without the patch, and replay the schedules that trigger the finding, and clean executions, against both builds. Comparing two builds of one commit separates the effect of the patch from every other upstream change.

Second, the \emph{kernel NAT testbed} replays findings through a Linux kernel NAT instead of the proxy. It joins three Linux network namespaces~\cite{man-network-namespaces} with veth links~\cite{man-veth}. The middle namespace is a router that applies source NAT with iptables (MASQUERADE)~\cite{man-iptables} and forces a rebinding by flushing its connection-tracking table~\cite{sw-conntrack-tools}. Its tc netem~\cite{hemminger2005network} adds 25\,ms of delay in each direction, a 50\,ms RTT. On the router, tc pedit can clear the ECN bits~\cite{man-tc-pedit}, and tcpdump records every packet. No packet crosses the loopback interface.

For the anti-amplification findings, the testbed counts bytes in the \emph{pre-validation window}, the first 49.5\,ms after the rebinding. It counts the bytes that the server sends to the new address and the client datagrams under 1,200\,B that the server receives, so a padded PATH\_RESPONSE never counts as received data. Over a 50\,ms RTT no PATH\_RESPONSE from the client, padded or not, can reach the server within the window, so every byte that the server sends there goes to an unvalidated address. We report the bytes over the \emph{3$\times$ budget}, three times the client bytes received there.

%% file: update/tables/language.tex
\begin{table}[t]
\caption{\textbf{The schedule language.} Each rule is a match (left) and an action (right), and the bounds keep every schedule something a real path can do.}
\label{tab:language}
\footnotesize
\setlength{\tabcolsep}{3pt}
\begin{tabularx}{0.475\linewidth}[t]{@{}l >{\raggedright\arraybackslash}X l@{}}
\toprule
Match & Selects datagrams & Bound \\
\midrule
direction & of one direction or both & -- \\
index range & by per-direction position & span $\le$ 24 \\
time window & in an interval of the execution & $\le$ 1,200\,ms \\
header type & Initial, Handshake or 1-RTT & -- \\
size & up to a given size & -- \\
after a rebinding & once a rebinding has happened & -- \\
maximum hits & up to a given count & $\le$ 25 \\
\bottomrule
\end{tabularx}\hfill
\begin{tabularx}{0.505\linewidth}[t]{@{}l >{\raggedright\arraybackslash}X l@{}}
\toprule
Action & Effect & Bound \\
\midrule
drop & discard the datagram & -- \\
delay & deliver the datagram later & 20--400\,ms \\
duplicate & deliver a second copy later & 20--400\,ms \\
batch & release 2--16 datagrams together & 40--250\,ms \\
NAT rebinding & new port or back to the old one, old mapping alive or gone & -- \\
ECN rewrite & Not-ECT (not ECN-capable), ECT(0) or ECT(1) (ECN-capable), or CE (congestion experienced) & -- \\
\bottomrule
\end{tabularx}
\end{table}

%% file: update/tables/monitors.tex
\begin{table}[t]
\caption{\textbf{The ten monitors.} ECT is the ECN-capable mark, and $T$ is the clean transfer time.}
\label{tab:monitors}
\footnotesize
\setlength{\tabcolsep}{3pt}
\begin{tabularx}{\linewidth}{@{}l >{\raggedright\arraybackslash}p{2.1cm} >{\raggedright\arraybackslash}p{2.0cm} >{\raggedright\arraybackslash}X@{}}
\toprule
ID & Monitor & Requirement & Fires when \\
\midrule
M1 & PTO backoff & 9002~\S6.2.1 \textsc{must}, \S6.2 liveness & over at least 800\,ms of loss, two consecutive gaps between server probes grow by less than 1.35$\times$ (server datagrams within 12\,ms count as one probe), or after a bounded loss the server is silent for $\ge$\,2,200\,ms mid-transfer \\
M2 & Amplification after a rebinding & 9000~\S8, \S9.3 \textsc{must} & on a new path not yet validated, the server has sent more than 3.05$\times$ the bytes received on it and more than 64 bytes over 3$\times$ \\
M3 & ECN validation & 9000~\S13.4.2.2 \textsc{must} & the path clears at least 85\% of the server's delivered ECT marks or changes them to ECT(1) (CE excluded), at least 80\% of the last 30\% of its packets still carry ECT (the late ECT share), and at least 40 packets and 1,500\,ms follow the first cleared mark \\
M4 & Mild reordering & 9002~\S6.1.1 liveness & the schedule only delays 2--6 packets by 40--100\,ms, and the transfer fails or exceeds \mbox{max(3.5\,s, 4.5\,$T$)} \\
M5 & Handshake amplification & 9000~\S8.1 \textsc{must} & with no Retry, the server has sent more than 3.05$\times$ the bytes received, and more than 64 bytes over 3$\times$, before the first client Handshake or 1-RTT packet arrives \\
M6 & Batched ACKs & 9002~\S7 liveness & the schedule only batches ACKs, and the transfer fails or exceeds \mbox{max(4\,s, 5.0\,$T$)} \\
M7 & Deadlock after an outage & 9002~\S6.2 liveness & the schedule is only a bounded outage or loss, and the transfer never completes \\
M8 & Deadlock after a rebinding & 9000~\S9.3, \S13.3 liveness & one rebinding with at most 5 dropped packets, and the connection fails or ends abnormally \\
M9 & Repeated rebinding & 9000~\S9.3 liveness & two or more rebindings with at most 2 dropped packets, and the connection fails \\
M10 & Server crash & -- & the server process exits abnormally \\
\bottomrule
\end{tabularx}
\end{table}

%% file: update/sections/4_bugs.tex
\section{Findings in Production QUIC Stacks}
\label{sec:bugs}

\subsection{Setup}
\label{sec:bugs-setup}

We built the 15 stacks of Table~\ref{tab:stacks}, most from their main branches of late November 2026, and ran client and server unmodified, as unprivileged processes. After the six original stacks, we added four further stacks, three stacks in which \sys finds nothing, and two stacks that we exclude (Section~\ref{sec:cases}). The workload is that of Section~\ref{sec:example}: one 256\,KB HTTP/3~\cite{rfc9114} download on a single stream, through the proxy on loopback, with 25\,ms of base delay each way unless noted.
The findings on the six original stacks come from search campaigns, and those on the four further stacks from a hand-picked set of schedules, each followed by manual root-cause analysis. %
\sys's default generator, templates + random, rediscovers B13, B14, B15, B16 and B18 in 7 to 15 of 15 random seeds, and the monitor of B19 fires in all 15 (Section~\ref{sec:eval-search}).

\input{update/tables/stacks}

\subsection{What Counts as a Finding}
\label{sec:bugs-vetting}

A reproduced alert becomes a \emph{finding} when it meets three conditions. (1)~It recurs in at least two of three solo replays of 15\,s (Section~\ref{sec:design-replay}). (2)~We trace it to a root cause in the upstream source or, with a debugger, in the running binary. (3)~It deviates from a normative requirement of RFC~9000 or RFC~9002, or it is a liveness failure under RFC-legal network events, or a congestion-control stall. A finding is one root cause, and several reproduced alerts can share it. We mark with $\dagger$, and still count, a finding whose behaviour an upstream source comment or test documents.

\input{update/tables/findings}

Table~\ref{tab:findings} lists the 17 findings, of three kinds, in 10 of the 13 production stacks. Eight deviate from a \must-level requirement of RFC~9000: the anti-amplification limit (B3, B4, B13, B16, B18, B19) or ECN validation (B5, B15). Seven are liveness failures: the transfer does not complete (B1, B2, B7, B9, B14) or the connection is closed (B10, B11). Two are congestion-control stalls (B6, B8).

\subsection{Case Studies}
\label{sec:cases}

\para{Four stacks exceed the anti-amplification limit at a new address.}
After a NAT rebinding, the server receives the client's packets from an address it has not validated. The anti-amplification limit of RFC~9000, \S8 applies to that address (Section~\ref{sec:mechanisms}), and an endpoint that sends data to an unvalidated address ``\must protect against potential attacks'' (\S9.3). Four stacks in three languages exceed it, each through a different flaw in its accounting.
In quic-go, the witness of B3 rebinds the client with the old mapping gone and drops its next four datagrams. %
The first packet to reach the server from the new port is the client's own 31-byte 1-RTT packet, and the server answers with a 1,200-byte path probe: 38.71$\times$ the bytes received, 1,107 bytes over the 93 bytes that the limit allows. A PATH\_CHALLENGE is padded to 1,200 bytes ``unless the anti-amplification limit for the path does not permit sending a datagram of this size'' (\S8.2.1). The server pads every probe (\code{packet\_packer.go}) and keeps no per-path byte budget (\code{path\_manager.go}).

The other three stacks document their excess. s2n-quic (B13$^{\dagger}$) keeps a budget per path, but the function that sizes the next datagram does not consult it, and the counter of the remaining budget stops at zero, so the deficit is forgotten (\code{path/mod.rs}). A source comment says this ``may result in sending slightly more than 3x bytes'', and an upstream unit test asserts it. On loopback it reaches 23.62$\times$.
quinn (B16$^{\dagger}$) checks its budget for one more byte and then sends a whole datagram: ``If there is any anti-amplification budget left, we always allow a full MTU to be sent'' (\code{connection/mod.rs}). After a rebinding this rule gives 13 to 39$\times$ in 25 of 25 runs.
mvfst (B18$^{\dagger}$) credits an unvalidated path with five full datagrams of 1,232\,B for every packet it receives, whatever its size, which a source comment calls ``intentionally not RFC 9000's limit of three times the bytes received'' (\code{QuicPathManager.cpp}). On loopback this gives 171 to 308$\times$, in 5 of 5 runs on 10 of 11 rebinding schedules.

The limit guards against a peer ``spoofing its source address to cause an endpoint to send excessive amounts of data to an unwilling host'' (\S9.3.1). An on-path attacker could cause a migration by ``copying and forwarding a packet with a spoofed address'' (\S9.3.2), and each such packet buys 6,160\,B at mvfst.

The excess remains through a real kernel NAT. We replayed the rebinding on the kernel NAT testbed (Section~\ref{sec:design-validation}) under two captures: the standard capture forwards every packet, and the strict capture drops client packets of 1,100\,B or more for about 0.6\,s after the rebinding, so a padded PATH\_RESPONSE cannot validate the path. Within the pre-validation window, quinn sends 1,092 to 1,318\,B over the 3$\times$ budget under the strict capture, s2n-quic 1,093 to 9,837\,B across both captures, and mvfst 1,016 to 60,424\,B under the standard capture, up to 59.01\,KiB (Figure~\ref{fig:validation}b, Table~\ref{tab:app-kernel}). The peak ratios are 41.76$\times$, 23.62$\times$ and 157.14$\times$.

\para{B9: one rebinding deadlocks MsQuic.}
B9, the deadlock of Section~\ref{sec:example} (Figure~\ref{fig:example}), needs a single rule because three defects combine. First, the server sends two PATH\_CHALLENGE frames 0.07\,ms apart, one to each port. With the old mapping alive, both reach the client's one socket and are read in one \code{recvmmsg} call. The client keeps one 8-byte response buffer per path (\code{connection.c}), so the old-port challenge overwrites the new-port one. Without the echo (RFC~9000, \S8.2.2), the new path is never validated. Second, once an acknowledgment lifts the server's anti-amplification block on the new path, \code{QuicPathSetAllowance} (\code{path.c}) resumes sending only if a connection-level send flag is set, and ignores the queued stream data. Third, at 1,000\,ms the validation timer removes the new path and the server returns to the old one, but the timer handler (\code{connection.c}) does not restart sending, and both endpoints stay silent. We confirmed each step with a debugger (GDB) on commit \texttt{453ec838}, which differs from \texttt{aa31c3f} only in one README line. %
On that commit, the server's second defect alone deadlocks 4 of 5 runs with a picoquic client when the old mapping is gone.

\para{B14: one lost packet stalls lsquic.}
When the client appears at a new address, the lsquic server schedules one PATH\_CHALLENGE. It arms the alarm that repeats a challenge only for a validated path (\code{lsquic\_full\_conn\_ietf.c}), so a lost challenge is never sent again and the new path is never validated. RFC~9000 sets the validation timer so ``that loss of a single PATH\_CHALLENGE or PATH\_RESPONSE frame does not cause path validation failure'' (\S8.2.4). On master at \texttt{9efd389}, a rebinding at the client's 8th or 10th datagram with the old mapping gone and one dropped packet stalls every transfer: 0 of 10 complete. With our patch, 10 of 10 complete, in 962 and 960\,ms.

\para{Other liveness and ECN findings.}
After a 200\,ms outage, picoquic stops probing: the fast path that builds the later packets of one system call never re-arms the PTO timer (B1, \code{sender.c}). It also sets its ECN mark once per socket and never validates the ECN counts in acknowledgments (B5).
lsquic release 4.3.2 skips ECN validation on an acknowledgment that carries no ECN counts, which RFC~9000 counts as a failed validation (\S13.4.2.1), and keeps marking (B15, \code{lsquic\_send\_ctl.c}). lsquic fixed it upstream in 4.12.0, and master at \texttt{9efd389} raises no alert.
In quiche, the per-path recovery state after a rebinding skips loss detection, and a lost packet is never sent again (B2).
After the client's port changes and later changes back, a PATH\_CHALLENGE that quiche's acknowledgment-based loss detection declares lost is never sent again, and validation never completes (B7). The library also activates a path whose validation has failed and closes the connection with a PROTOCOL\_VIOLATION error (B10).
After a rebinding, neqo on main at \texttt{c8b0457a} probes the new and the old path and repeats each probe after one PTO (\code{path.rs}). Both paths run out of probes during a 900\,ms outage and are removed, and the server closes the connection instead of reverting to the old validated path (\S9.3.2). Only 2 of 10 transfers complete (B11), and 19 of 20 on main at \texttt{9c7933b}.

\para{Handshake amplification and congestion-control stalls.}
quic-go also exceeds the limit during the handshake (\S8.1), on another send path, when the client's Handshake and 1-RTT packets are dropped for 1.2\,s (B4). Before it builds a packet, quic-go tests whether the bytes sent have reached the limit (\code{sent\_packet\_handler.go}) and does not cut the packet to the remaining budget. The server ends at 3.086$\times$, just above the limit.
mvfst applies its per-packet credit, documented in the same way, during the handshake too, and sends 8.499$\times$ what it received (B19$^{\dagger}$, \code{ServerStateMachine.cpp}). s2n-quic and quinn also exceed the handshake limit, at 3.124$\times$ (10 of 10 runs) and 3.395$\times$ (5 of 5).
After one lost handshake packet, the transfer takes 7.2\,s with quiche (B6) and 7.7\,s with ngtcp2 (B8), instead of about 1.7\,s and 3.9\,s with our patches.

\para{Stacks with no finding.}
aioquic passes 21 of 21 schedules of the hand-picked set and xquic 20 of 21, and the monitors raise no alert on either. NGINX's QUIC module completes a clean transfer, two rebinding schedules and, in 3 of 3 runs, a rebinding with one dropped packet, at exactly 3.00$\times$ the bytes received, with an lsquic 4.12.0 client. We ran no rebinding schedules on two stacks whose servers send the disable\_active\_migration transport parameter. The documentation of Go's x/net/quic package calls it work in progress and says that address migration is not supported. HAProxy passes 10 of 10 schedules without a rebinding.

\subsection{Patches on the Same Commit}
\label{sec:bugs-patches}

\begin{figure}[t]
  \centering
  \includegraphics[width=\linewidth]{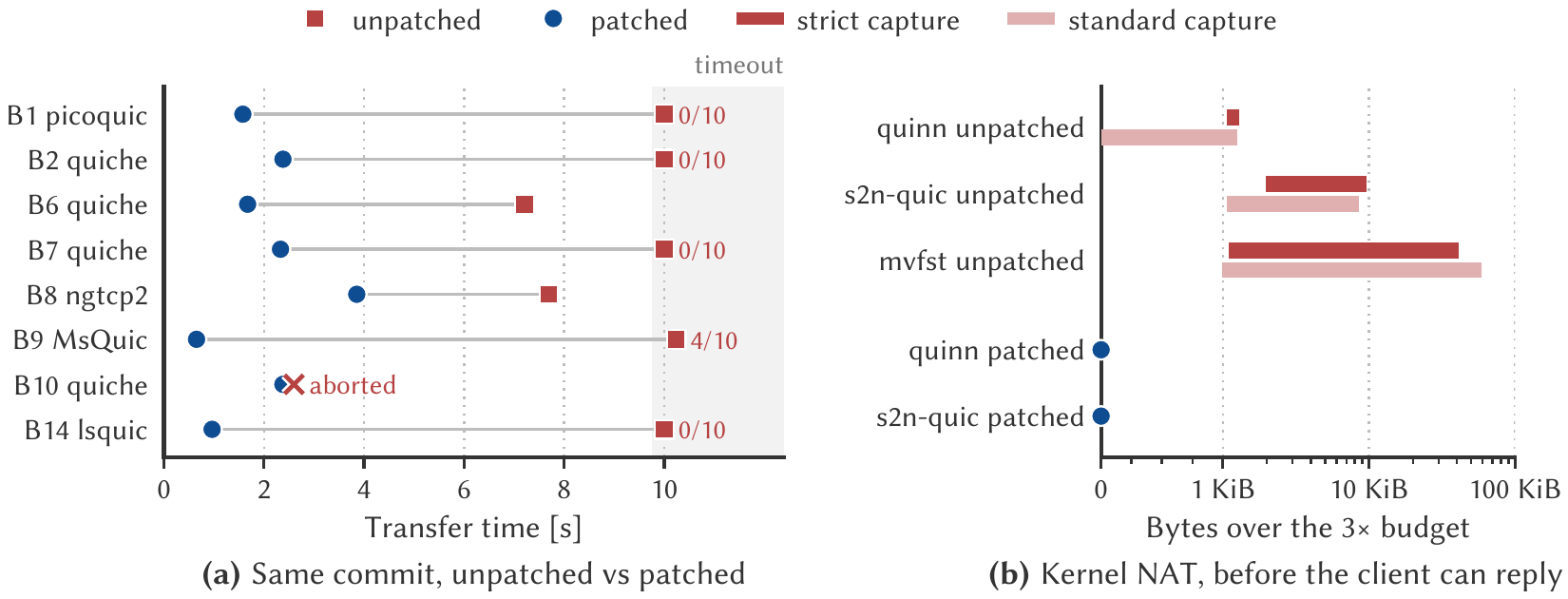}
  \caption{\textbf{Patched builds finish the witness of each finding within 4\,s (a) and send nothing over the 3$\times$ budget (b).} (a) Transfer time of the unpatched (square) and patched (circle) build of one commit for each patched liveness failure and congestion-control stall, where a square in the grey band, from the 10\,s run timeout, is a transfer most runs do not finish and the cross marks the unpatched B10 build aborting after 2.6\,s. (b) Range over trials of the bytes a server sends to the client's new address beyond three times what it received, before the client can reply, on the kernel NAT testbed (axis linear up to 1\,KiB, logarithmic above).}
  \Description{Two panels. Left: transfer time of unpatched and patched builds for B1, B2, B6, B7, B8, B9, B10 and B14; every patched build finishes within 4 s, the unpatched builds reach the 10 s timeout or take 7 to 8 s, and unpatched B10 aborts. Right: bytes over the three-times budget on the kernel NAT testbed for unpatched quinn, s2n-quic and mvfst and patched quinn and s2n-quic; the patched builds send 0 bytes over the budget.}
  \label{fig:validation}
\end{figure}

We patched 13 findings in 8 stacks (Table~\ref{tab:findings}). We compared each patched build with an unpatched build from the same commit, using both the failing tests and clean runs (Section~\ref{sec:design-validation}). We checked whether the transfer completed and, for RFC deviations, whether the build followed the requirement. The patched builds completed the reported transfer tests (10 of 10, or 5 of 5 clean), except MsQuic with an added 450\,ms outage (6 of 10) and lsquic with two drops (2 of 10, Figure~\ref{fig:validation}a). The patched builds stay at or below 3.00$\times$ for B3, B4 and B16 and at exactly 3.000$\times$ for B13, and the patched picoquic stops marking after a failed ECN validation (B5). Clean transfers still complete with the patched builds of B1 to B5, B8, B9, B13, B14 and B16.
Replaying a witness also checks that a patch is complete. Our first B4 patch clamped the main send path of quic-go, and replay exposed two further unclamped send paths, for ACK-only packets and handshake probes. Our final patch clamps them too.
The upstream unit tests we ran pass (quiche 1,282 of 1,282, quinn 358 + 3, picoquic 8 of 8, the quic-go \code{ackhandler}, path and packer tests, and neqo 1,105 of 1,105 for a B11 patch that we do not count). A unit test of the changed ngtcp2 code recovers 13.0$\times$ faster. s2n-quic passes 387 of 388, and the failing test asserts the old overshoot. The patched MsQuic builds with \code{-Werror}.

\subsection{Off Loopback and with Other Clients}
\label{sec:bugs-general}

Patched quinn and s2n-quic send exactly 3.00$\times$ the bytes received, 0\,B over the budget, in every trial on the kernel NAT testbed (Figure~\ref{fig:validation}b). Earlier replays on the testbed reproduce four more findings. For B3 they counted bytes before we limited the count to the pre-validation window. picoquic deadlocks after an outage in 3 of 5 runs, while quic-go completes 5 of 5 (B1). quiche completes 0 of 5 transfers after a rebinding with one drop, and ngtcp2 5 of 5 (B2). With tc pedit clearing the ECN bits, picoquic still marks 60 of 60 late packets, and ngtcp2 0 of 9 (B5). quic-go exceeds the limit in 2 of 3 runs, at 32.43$\times$ and 1.06\,KiB over the budget, while ngtcp2 stays at or below 1.57$\times$ (B3).

A server finding can also depend on the client. With clients from other projects, B13 reproduces with picoquic (18.97$\times$), B2, B5 and B7 with aioquic and lsquic, B1 with aioquic and B10 with lsquic, each in at least 2 of 3 runs (Table~\ref{tab:app-interop}). Two pairs do not reproduce (0 of 3): B1 with an lsquic client and B10 with an aioquic client, whose retransmissions prevent the stall.
B1 also triggers in 5 of 5 runs under three noisy profiles ($\pm$5 to $\pm$15\,ms of delay variation, one with 1\% loss), B11 with downloads of 64\,KB to 1\,MB, and B1, B2, B8, B10 and B11 with four streams in at least 2 of 3 runs.

%% file: update/tables/stacks.tex
\begin{table}[t]
\caption{\textbf{The 13 tested stacks and the 2 excluded ones.} Version or commit identifies the build, and Findings counts the findings of Table~\ref{tab:findings} in each stack.}
\label{tab:stacks}
\footnotesize
\setlength{\tabcolsep}{4pt}
\begin{tabularx}{\linewidth}{@{}l l l >{\raggedright\arraybackslash}X r@{}}
\toprule
Stack & Maintainer & Language & Version or commit & Findings \\
\midrule
\multicolumn{5}{@{}l}{\emph{Six original stacks}} \\
quiche~\cite{sw-quiche} & Cloudflare & Rust & \texttt{ac43c0d} & 4 \\
picoquic~\cite{sw-picoquic} & Private Octopus & C & \texttt{92fa226} & 2 \\
quic-go~\cite{sw-quic-go} & community & Go & \texttt{12eabe9} & 2 \\
ngtcp2~\cite{sw-ngtcp2} & community & C & \texttt{2ad2b84} & 1 \\
MsQuic~\cite{sw-msquic} & Microsoft & C, C++ & main at \texttt{aa31c3f} (development version 2.7.0) & 1 \\
neqo~\cite{sw-neqo} & Mozilla & Rust & main at \texttt{c8b0457a}$^{a}$ & 1 \\
\multicolumn{5}{@{}l}{\emph{Four further stacks}} \\
s2n-quic~\cite{sw-s2n-quic} & AWS & Rust & main at \texttt{e11382f} & 1 \\
lsquic~\cite{sw-lsquic} & LiteSpeed & C & master at \texttt{9efd389} (version 4.12.0); release 4.3.2$^{b}$ & 2 \\
quinn~\cite{sw-quinn} & community & Rust & main at \texttt{815162b} (unreleased 0.12.0) & 1 \\
mvfst~\cite{sw-mvfst} & Meta & C++ & main, late November 2026 & 2 \\
\multicolumn{5}{@{}l}{\emph{Stacks with no finding}} \\
aioquic~\cite{sw-aioquic} & community & Python & \texttt{b541fe0} (release 1.9.2) & 0 \\
xquic~\cite{sw-xquic} & Alibaba & C & main, late November 2026 & 0 \\
NGINX's QUIC module~\cite{sw-nginx-quic} & nginx & C & nginx 1.29.4 & 0 \\
\multicolumn{5}{@{}l}{\emph{Excluded stacks (no rebinding schedules)}} \\
Go's x/net/quic~\cite{sw-go-x-net-quic} & Go project & Go & -- & -- \\
HAProxy~\cite{sw-haproxy} & community & C & 3.5-dev & -- \\
\bottomrule
\end{tabularx}

\smallskip
\raggedright\scriptsize
$^{a}$\,B11 does not reproduce on main at \texttt{9c7933b} (Section~\ref{sec:cases}).\quad
$^{b}$\,B15 is found in release 4.3.2, and master no longer has it.
\end{table}

%% file: update/tables/findings.tex
\begin{table}[t]
\caption{\textbf{The 17 findings, by kind.} Each row gives the trigger, the RFC section, the root cause with its source file, and the result on the same commit without and with our patch, or why there is no patch.}
\label{tab:findings}
\scriptsize
\setlength{\tabcolsep}{2.5pt}
\begin{tabularx}{\linewidth}{@{}l l >{\raggedright\arraybackslash}X >{\raggedright\arraybackslash}p{1.4cm} >{\raggedright\arraybackslash}X >{\raggedright\arraybackslash}p{2.25cm}@{}}
\toprule
ID & Stack & Trigger & RFC & Root cause & Unpatched $\rightarrow$ patched \\
\midrule
\multicolumn{6}{@{}l}{\emph{\textsc{must}}} \\
B3 & quic-go & rebinding (gone), then four client datagrams dropped & 9000~\S8, \S9.3, \S8.2.1 & every path probe padded, no per-path budget (\texttt{path\_manager.go}) & over 3$\times$: 10/10 $\rightarrow$ 0/10 \\
B4 & quic-go & client's Handshake and 1-RTT packets dropped, 1.2\,s & 9000~\S8.1 & limit tested before a packet, not for its size (\texttt{sent\_packet\_handler.go}) & over 3$\times$: 10/10 $\rightarrow$ 0/10 \\
B5 & picoquic & path clears the server's ECN marks & 9000~\S13.4.2.2 & ECN counts never validated (\texttt{frames.c}) & keeps marking: 10/10 $\rightarrow$ 0/10 \\
B13$^{\dagger}$ & s2n-quic & rebinding; or Handshake packets dropped & 9000~\S8, \S9.3; \S8.1 & datagram size ignores the remaining budget (\texttt{path/mod.rs}) & over 3$\times$: 7/10, 6/10, 10/10 $\rightarrow$ 0/10 each \\
B15 & lsquic & path clears the server's ECN marks & 9000~\S13.4.2.1--2 & ACK without ECN counts skips validation (\texttt{lsquic\_send\_ctl.c}) & not patched: fixed upstream in 4.12.0 \\
B16$^{\dagger}$ & quinn & rebinding; or Handshake packets dropped & 9000~\S8, \S9.3, \S8.2.1; \S8.1 & full datagram sent on 1\,B of budget (\texttt{connection/mod.rs}) & over 3$\times$: 30/30 $\rightarrow$ 0/30 \\
B18$^{\dagger}$ & mvfst & rebinding (10 of 11 schedules) & 9000~\S8, \S9.3 & five datagrams of credit per received packet (\texttt{QuicPathManager.cpp}) & not patched: mvfst not rebuilt \\
B19$^{\dagger}$ & mvfst & client's Handshake packets dropped & 9000~\S8.1 & same credit in the handshake (\texttt{ServerStateMachine.cpp}) & not patched: documented as intended \\
\addlinespace
\multicolumn{6}{@{}l}{\emph{Liveness}} \\
B1 & picoquic & 200\,ms outage & 9002~\S6.2 & PTO timer not re-armed on the fast send path (\texttt{sender.c}) & deadlocks: 10/10 $\rightarrow$ 0/10 \\
B2 & quiche & rebinding (gone), then one server packet dropped & 9000~\S13.3, 9002~\S6.1 & per-path recovery state after the rebinding (\texttt{recovery.rs}, \texttt{path.rs}) & complete: 0/10 $\rightarrow$ 10/10 \\
B7 & quiche & client's port changes and changes back & 9000~\S9.3, \S13.3 & lost PATH\_CHALLENGE never sent again (\texttt{lib.rs}, \texttt{path.rs}) & complete: 0/10 $\rightarrow$ 10/10 \\
B9 & MsQuic & one rebinding (alive), no loss & 9000~\S8.2.2 & response overwritten, sending not resumed (\texttt{connection.c}, \texttt{path.c}) & complete: 4/10 $\rightarrow$ 10/10$^{a}$ \\
B10 & quiche & rebinding (alive), then one server packet dropped & 9000~\S8.2, \S9.3.2 & failed path made active, then connection closed (\texttt{path.rs}, \texttt{lib.rs}) & complete: 0/10 $\rightarrow$ 10/10 \\
B11 & neqo & rebinding (alive), client packets dropped for 900\,ms & 9000~\S9.3, \S9.4 & both paths removed (\texttt{path.rs}) & not patched: 2/10 complete on \texttt{c8b0457a}, 19/20 on \texttt{9c7933b} \\
B14 & lsquic & rebinding (gone), one packet dropped & 9000~\S8.2.4 & challenge repeated only on a validated path (\texttt{lsquic\_full\_conn\_ietf.c}) & complete: 0/10 $\rightarrow$ 10/10$^{b}$ \\
\addlinespace
\multicolumn{6}{@{}l}{\emph{CC stall}} \\
B6 & quiche & one lost Handshake packet & 9002~\S7 & congestion and recovery state after a lost Handshake packet & over 4\,s: 10/10 $\rightarrow$ 0/10 \\
B8 & ngtcp2 & one lost Handshake packet & 9002~\S7 & congestion and recovery state after a lost Handshake packet & over 4\,s: 10/10 $\rightarrow$ 0/10 \\
\bottomrule
\end{tabularx}

\smallskip
\raggedright\scriptsize
(alive), (gone): the old mapping after the rebinding.\quad
$^{\dagger}$\,Behaviour that an upstream source comment or test documents.\quad
Liveness and stall rows give the section of the mechanism.\quad
$^{a}$\,Rebinding at the client's 12th datagram. At the 10th: 8/10 $\rightarrow$ 10/10. With an added 450\,ms outage: 1/10 $\rightarrow$ 6/10.\quad
$^{b}$\,With two dropped packets at the client's 12th datagram: 0/10 $\rightarrow$ 2/10.\quad
B12 and B17 are candidates that did not meet the counting rule. Without the four $\dagger$ findings, 13 remain.
\end{table}

%% file: update/sections/5_eval.tex
\section{Evaluation}
\label{sec:eval}

On the workload of Section~\ref{sec:bugs-setup}, this section measures the cost of the test loop, compares schedule generators under one oracle (Section~\ref{sec:eval-search}), and asks how often the monitors raise false alerts (Section~\ref{sec:eval-precision}) and whether two open-weight LLMs can draft the monitors from RFC text (Section~\ref{sec:eval-synthesis}).

\subsection{Cost of the Test Loop}
\label{sec:eval-harness}

On quic-go at a 50\,ms RTT, throughput grows from 3.47 executions per second with one worker to 45.44 with 16 workers (13.10$\times$). All 144 clean transfers complete, and no monitor fires.

\subsection{Comparison of Schedule Generators}
\label{sec:eval-search}

With the monitors and the replays in place, generators without templates already rediscover findings, the seven templates add to them on the stacks they were written for, and searching beyond the templates adds nothing within 45\,s. A time limit on the transfer would flag the liveness failures and the stalls, but the 8 \must-level deviations need the RFC monitors (Appendix~\ref{sec:app-monitors}).

We compare six generators, which share the monitors and the replay rule. Three start from the seven templates of Section~\ref{sec:design-search}: templates + random (\sys's default), templates + evolution and templates + MAP-Elites. Three do not. The \emph{Interop scenarios} are the Interop Runner's ten standard test scenarios~\cite{seemann2020automating,sw-quic-interop-runner}, run through \sys's proxy, monitors and replays. \emph{Non-reactive random} fixes random impairments before the run, so no rule reacts to the connection. \emph{Uniform random} draws every schedule uniformly from the schedule language. On the six original stacks, each of the five other generators runs once per stack with each of 15 random seeds, in the 45\,s runs of Section~\ref{sec:design-search}: 450 runs and 744 replays. On the four further stacks, non-reactive random, uniform random and templates + random do the same, in 180 runs. On lsquic the search runs release 4.3.2.

An alert counts when its replays reproduce it and its stack and monitor map it to a known finding. We count the findings rediscovered by the runs of one seed on a group of stacks. On the six original stacks this is at most 8: B6 and B8 have no monitor that reports them within 45\,s, and B2 and B10 share a stack and a monitor. On the four further stacks it is at most 5 (B13, B14, B15, B16 and B18). B19 is scored apart: its monitor fires in all 15 seeds of templates + random and in 1 of 15 of each other generator.
We report this count as findings per seed, the mean over the 15 seeds, and compare two generators seed by seed with an exact paired sign-flip test.

\begin{figure}[t]
  \centering
  \includegraphics[width=\linewidth]{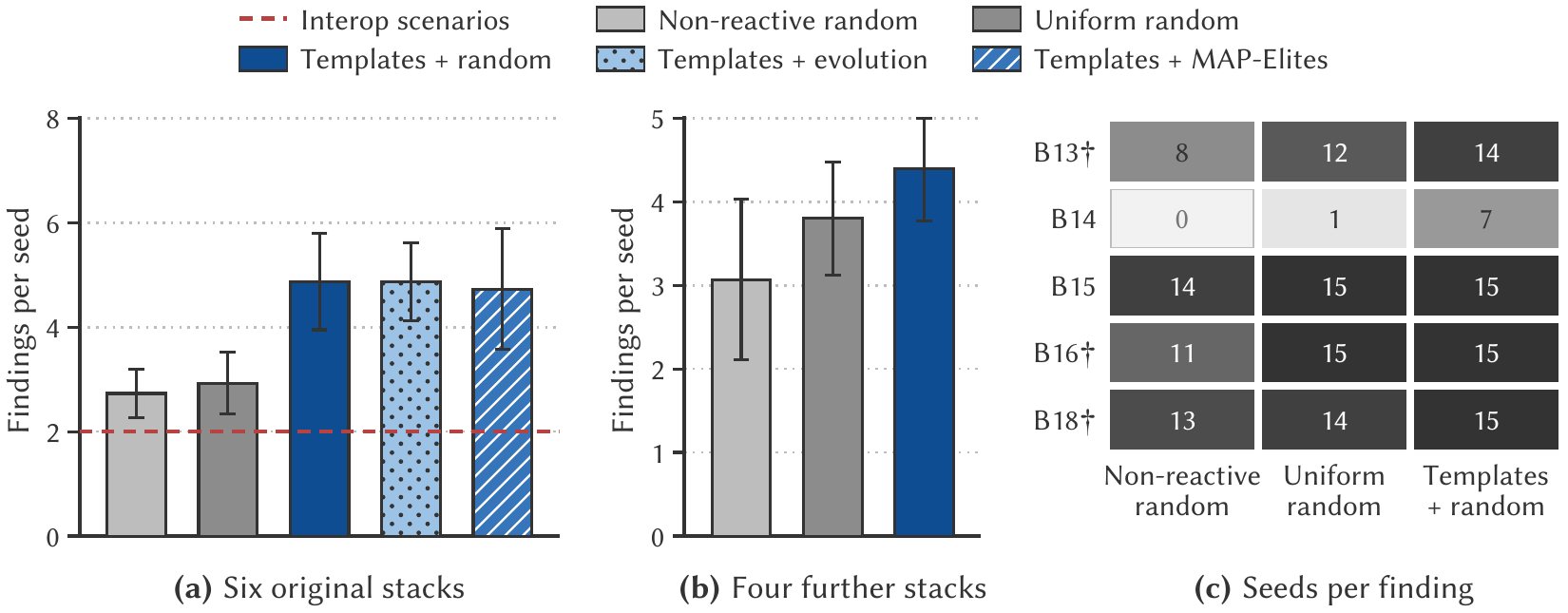}
  \caption{\textbf{Templates + random rediscovers the most findings, and evolution and MAP-Elites add nothing within 45\,s.} (a, b) Findings rediscovered per seed on the six original and the four further stacks (mean over 15 seeds, whisker one standard deviation clipped at 5 in (b), dashed line the Interop scenarios), and (c) seeds out of 15 that rediscover each finding of the further stacks.}
  \Description{Three panels. Bar charts of findings per seed for five generators on the six original stacks, with a dashed line at 2 for the Interop scenarios, and for three generators on the four further stacks. A grid gives, for five findings and three generators, the number of seeds out of 15 that rediscover the finding.}
  \label{fig:synthesis}
\end{figure}

\para{Six original stacks.}
On the six stacks we used to develop the templates, each search had 45\,s per run. Uniform random rediscovered 2.93~$\pm$~0.59 of the eight known findings per seed. Non-reactive random rediscovered 2.73~$\pm$~0.46, and the Interop scenarios rediscovered 2 (B1 and B9, Figure~\ref{fig:synthesis}a). Adding the templates to uniform random raised the mean to 4.87~$\pm$~0.92, an increase of 65.9\% (73 against 44 findings over the 15 seeds). It finds more in 14 of the 15 seeds and as many in one ($p = 1.22\times10^{-4}$). Templates + evolution finds 4.87~$\pm$~0.74 ($p = 1.00$) and templates + MAP-Elites 4.73~$\pm$~1.16 ($p = 0.85$).

\para{Four further stacks.}
On s2n-quic, lsquic, quinn and mvfst the order holds with a smaller margin (Figure~\ref{fig:synthesis}b). Non-reactive random finds 3.07~$\pm$~0.96 of the 5 findings per seed, uniform random 3.80~$\pm$~0.68 and templates + random 4.40~$\pm$~0.63. Templates + random finds 15.8\% more than uniform random (10 wins, 2 losses and 3 ties over the 15 seeds, unadjusted $p = 0.033$). It finds 43.5\% more than non-reactive random (12 wins and 3 ties, $p = 0.00049$). Most of the margin over uniform random is B14, the lsquic liveness failure. Templates + random finds it in 7 of the 15 seeds and uniform random in 1, which makes 6 of its 9 extra rediscoveries (Figure~\ref{fig:synthesis}c).

\subsection{Monitor Precision}
\label{sec:eval-precision}

The revised monitors raise few false alerts, and on the six original stacks none of them recurs in all three replays. We ran 1,200 executions, 200 uniform random schedules on each original stack, and judged each with both the initial and the revised monitors of Section~\ref{sec:design-monitors} (Table~\ref{tab:precision}). For this table, we count a false alert as reproducible only if it recurs in all three replays. This is stricter than the two-of-three threshold used to retain alerts during search.

\input{update/tables/precision}

\para{Initial and revised monitors.}
The initial monitors raise 108 alerts, 71 of them true, that is, the execution does violate the monitored requirement. Of the 37 false alerts, 23 recur in all three replays, and all 23 are M9 alerts on quic-go transfers that complete. The revised M9 no longer fires on a transfer that completes. The revised monitors raise 84 alerts, the same 71 true ones and 13 false ones, none of which recurs in all three replays. Precision, the share of alerts that are true, rises from 65.74\% to 84.52\% for single alerts and from 75.53\% to 100.0\% after replay. Replay matters most during search, when executions run concurrently: there only 69.0\% to 77.9\% of each generator's alerts survive replay, which is why \sys replays every alert.

\para{Further stacks.}
On the four further stacks, the revised monitors raise 6 false alerts that replay reproduces.
Three are lsquic M1 alerts on paced retransmissions after an outage, which M1 takes for probes that do not back off. Three are mvfst M8 alerts: a rebinding before the handshake completes makes mvfst close the connection, which its default configuration does. Every one of the 14 reproduced alerts on these stacks that map to no finding has a known cause (Table~\ref{tab:app-triage}). Besides the 6 false alerts, 7 are an early connection abort of lsquic 4.3.2 that 4.12.0 fixes, and one is an lsquic abort after two rebindings in quick succession, which the B14 patch does not prevent.

\subsection{Can Two Open-Weight LLMs Draft the Monitors?}
\label{sec:eval-synthesis}

Monitors drafted from RFC text stay silent on clean traces but miss most clauses linked to a finding. We gave the two models, Qwen3-30B~\cite{yang2025qwen3,sw-qwen3-30b-a3b-instruct-2507} and Mistral-Small-24B~\cite{sw-mistral-small-24b-instruct-2501}, 20 RFC clauses, 15 of them linked to a finding on the six original stacks, as RFC prose with our schedule keys and numeric thresholds removed. A linked clause is caught when its drafted monitor fires on a trace of its finding and stays silent on held-out clean traces the model never sees. The drafts stay silent on 90\% to 100\% of the held-out clean traces but catch only 1 (Qwen3-30B) to 4 (Mistral-Small-24B) of the 15 linked clauses. Hand-audited monitors decide every verdict.

%% file: update/tables/precision.tex
\begin{table}[t]
\caption{\textbf{Monitor precision on the same 1,200 executions.} A false alert is reproducible when it recurs in all three replays, and precision after replay sets the true alerts against the reproducible false ones.}
\label{tab:precision}
\footnotesize
\setlength{\tabcolsep}{5pt}
\begin{tabular}{@{}l r r r r r r@{}}
\toprule
 & & & \multicolumn{2}{c}{False alerts} & \multicolumn{2}{c}{Precision} \\
\cmidrule(lr){4-5}\cmidrule(l){6-7}
Monitors & Alerts & True & All (per execution) & Reproducible & Single alert & After replay \\
\midrule
Initial & 108 & 71 & 37 (3.08\%) & 23 & 65.74\% & 75.53\% \\
Revised & 84 & 71 & 13 (1.08\%) & \best{0} & \best{84.52\%} & \best{100.0\%} \\
\bottomrule
\end{tabular}
\end{table}

%% file: update/sections/6_related.tex
\section{Discussion}
\label{sec:discussion}

\para{Lessons from the findings.}
The findings concentrate in per-path state: 10 of the 17 are triggered by a NAT rebinding. Several mishandle state that RFC~9000 keeps per path or address: the anti-amplification limit at a new address (B3, B13, B16, B18), ECN validation (B5, B15) and the timer that repeats a lost path probe (B14). Implementations should keep a budget, counter and timer per path, and tests should change the path while these are in use. Three of the four stacks that exceed the anti-amplification limit document the excess in a source comment or a test (Section~\ref{sec:cases}), so a stack's own tests can encode a deviation. The specification leaves implicit that a stalled transfer must resume: B1 and B2 stop a transfer for the rest of the run, yet no \must in their RFC sections (Table~\ref{tab:findings}) requires the transfer to complete.

\para{Limitations and scope.}
We wrote the seven templates knowing the findings on the six original stacks, and of the four further stacks only quinn and mvfst were tested after the last change to the templates. On these two stacks, all three generators rediscover B16 and B18 in 11 to 15 of the 15 seeds. Section~\ref{sec:eval-search} maps an alert to a finding by its stack and monitor, not by its root cause. Deployed unchanged on the further stacks, the revised monitors raise 6 reproducible false alerts (Section~\ref{sec:eval-precision}). The three on mvfst show that M8 should wait until the handshake is confirmed on slower stacks. Search and most replays run on loopback through the proxy, and the kernel NAT testbed covers the anti-amplification excess of three stacks and four more findings (Section~\ref{sec:bugs-general}). We did not rebuild mvfst with a patch, so our remedy for B18 is untested.
Each execution is one 256\,KB HTTP/3 download on one stream, except for the few replays of Section~\ref{sec:bugs-general} with other sizes or four streams, and a rebinding changes the client's port, not its address. Testing address changes, 0-RTT, key update~\cite{rfc9001} and multipath QUIC~\cite{rfc10069} needs new rules and monitors on the same proxy.

\section{Related Work}
\label{sec:related}

\para{Interoperability, scripted and formal-model tests.}
The QUIC Interop Runner~\cite{seemann2020automating,sw-quic-interop-runner} runs implementation pairs through a fixed list of scenarios such as loss, the amplification limit, ECN, rebinding and migration, each judged by a pass/fail check. QUIC-Tracker~\cite{piraux2018observing} tested draft-era servers with fixed scenarios. In packetdrill, hand-written timed scripts play the peer for TCP~\cite{cardwell2013packetdrill} and QUIC~\cite{goel2020testing}. Bishop et al. check traces of real TCP stacks against a rigorous specification~\cite{bishop2005rigorous,bishop2019engineering}. Ivy-QUIC~\cite{mcmillan2019formal} plays one endpoint and checks its peer against a hand-written formal model. Successors cover seven implementations~\cite{crochet2021verifying}, model picoquic's loss recovery in simulated time (NSCT)~\cite{rousseaux2024network}, add a virtual clock~\cite{rousseaux2026jade}, attacker models (NACT)~\cite{crochet2025formally} and a plugin framework with a network simulator (PANTHER)~\cite{crochet2026panther}. In contrast, \sys searches reactive schedules judged by timed monitors, needs no keys or protocol model and keeps both endpoints real.

\para{Fuzzers, model learning and attack studies.}
Greybox fuzzers test network protocols~\cite{pham2020aflnet,schumilo2022nyxnet}, and DPIFuzz~\cite{reen2020dpifuzz} and TCP-Fuzz~\cite{zou2021tcpfuzz} compare implementations on mutated QUIC streams and generated TCP inputs. MerCuriuzz~\cite{wang2026identifying}, whose findings include a Path Challenge Flood, Q3Fuzz~\cite{jafarov2026q3fuzz}, QUIC-Fuzz~\cite{ang2025quicfuzz} and QUIC-Attacker~\cite{erinola2026breaking} act as clients that craft frames or packets, Fuzztruction-Net~\cite{bars2024peer} injects faults into a real peer, Prognosis~\cite{ferreira2021prognosis} and QUICtester~\cite{ang2025automated} learn implementation state machines, and Bleem~\cite{luo2023bleem} and SNAKE~\cite{jero2015leveraging} craft or alter packets from a proxy. QUICforge~\cite{gbur2023quicforge} forges requests through migration and other features and finds anti-amplification limits missing or insufficient in some of 13 servers. Buchet and Pelsser~\cite{buchet2025study} measure whether deployed servers enforce them in the handshake and after migration. Others test servers against RFC security considerations~\cite{peters2026quick} and measure migration and pacing~\cite{buchet2025analysis,kempf2025quic}, and Kosek et al. measure how TCP hosts on the Internet conform to \must requirements~\cite{kosek2020must}. In contrast, \sys sits between two unmodified endpoints, never forges or alters a QUIC packet and needs no code coverage.

\para{Search over network conditions.}
AdvNet~\cite{ahmed2026advnet} searches bandwidth and latency traces, scores a controller against a reference, and reports two Linux kernel bugs, and a reinforcement-learning adversary generates such conditions~\cite{gilad2019robustifying}. HarmGen~\cite{ware2026improving} searches static settings where one controller harms another, and CC-Fuzz~\cite{ray2022ccfuzz} found a permanent BBR stall in simulation. CCLab~\cite{chen2026cclab} and TCPwn~\cite{jero2018automated} react to the protocol under test, MoDist~\cite{yang2009modist} and randomized testing with probabilistic guarantees~\cite{ozkan2018randomized} explore message orders in unmodified distributed systems, Turret~\cite{lee2014turret} and Gatling~\cite{lee2012gatling} search for performance attacks by malicious nodes, Mallory~\cite{meng2023greybox} learns which faults to inject, and CCAC and CCmatic reason over models~\cite{arun2021toward,agarwal2024towards}. In contrast, \sys places legal events at points of the exchange and judges runs by RFC requirements and by whether a transfer completes within a time limit, not by performance against a reference.

\para{Temporal-logic monitoring and search.}
Signed distances to the violation of a temporal-logic formula~\cite{fainekos2009robustness,donze2010robust} guide falsification in S-TaLiRo and Breach~\cite{annpureddy2011staliro,donze2010breach} and the robotic-vehicle fuzzer PGFUZZ~\cite{kim2021pgfuzz}. LTL-Fuzzer~\cite{meng2022linear} instruments protocol implementations and guides a fuzzer with untimed properties from RFCs. Asadian et al.~\cite{asadian2024monitor} monitor requirements of Datagram TLS and QUIC under symbolic execution. In contrast, \sys checks timed RFC requirements on the packet trace without source access. Guided by the robustness scores, templates + MAP-Elites rediscovers no more findings than templates + random within 45\,s (Section~\ref{sec:eval-search}).

\para{LLMs in testing.}
Eywa~\cite{mondal2026eywa} has an LLM write protocol models and compares DNS, BGP and SMTP implementations. CornerCase~\cite{singha2026cornercase} tests the boundaries of constraints an LLM extracts from RFCs, reaches QUIC only through TLS ClientHello fields, and names timing dependencies as future work. ChatAFL~\cite{meng2024large} guides a protocol fuzzer with grammars an LLM derives, and ProtocolGuard~\cite{song2026protocolguard} and RFCAudit~\cite{zheng2025rfcaudit} check code against RFC rules with an LLM. LLMs also localize faults~\cite{kang2024quantitative,yang2024large} and diagnose incidents~\cite{chen2024automatic}. Others translate text into temporal logic~\cite{cosler2023nl2spec,manas2024tr2mtl} or extract state machines and code from specifications~\cite{pacheco2022automated,yen2021semi,sharma2023prosper,alishtiaq2024hermes}. In contrast, \sys varies when events occur, not message contents, and keeps the model out of the loop.

%% file: update/sections/7_conclusion.tex
\section{Conclusion}
\label{sec:conclusion}

This paper asked whether ordinary, legal network events at the wrong moment break production QUIC stacks. \sys answers on unmodified endpoints: it places such events at chosen points of the exchange, judges each run with monitors derived from RFC requirements and confirms every alert by replay. We report three results. First, we reproduced 17 issues across 10 of the 13 QUIC stacks we tested. Second, the findings hold outside the test loop: each has a root cause in the source, we tested patches for 13 findings against unpatched builds from the same commits, and the anti-amplification excess remains through a Linux kernel NAT. Third, with an oracle derived from the RFCs the search can stay simple: even uniform random schedules rediscover findings, and seven RFC-clause templates find more. Ten of the 17 follow a NAT rebinding, so stacks should keep budgets, counters and timers per path and test them while the path changes. Legal packets at the wrong time are enough to break a production QUIC stack. We will release \sys and the witnesses and patches of its findings.

\para{Ethics.}
This work does not raise any ethical issues.

\para{Use of generative AI.}
No step of \sys uses an LLM. Two evaluations do, and Appendix~\ref{sec:app-ai} names their models.

%% file: update/sections/A_appendix.tex
\section{Supplementary Material}
\label{sec:appendix}

\subsection{Monitor Details and RFC Text}
\label{sec:app-monitors}
\input{update/tables/app_rfc}

Which checks does each monitor make beyond Table~\ref{tab:monitors}, and which RFC text stands behind each finding?
Beyond the condition in Table~\ref{tab:monitors}, each monitor checks the following before it fires.
M1 compares the gaps between clusters of server probes, where a doubling backoff gives a ratio of 2. It does so only when the loss period has at least two losses and no ACK progress, that is, fewer than four advancing acknowledgments from the client. M2 keeps one byte count per new port and counts the second copy of a duplicated datagram as received. M3 measures its 85\% threshold on delivered datagrams and does not count a mark overwritten by CE as cleared. After a rebinding it takes the late ECT share over the last 50\% of the server's packets. M1 decides no finding alone: B1, the only finding it reports, also fires M7 (Table~\ref{tab:app-interop}).

M5 ends its window at the earliest arrival of a client Handshake or 1-RTT packet, so reordering does not move it. M4, M6 and M7 skip a schedule with any rule other than those Table~\ref{tab:monitors} names. M7 accepts an outage of 200 to 1,050\,ms or a loss of at most 25 packets, and it requires data flowing both ways: at least eight server datagrams and five client datagrams. M8 does not count the pause that the anti-amplification limit requires when the old mapping is gone. M9 counts a switch back to the old port as a rebinding. The revision of Section~\ref{sec:design-monitors} changed four monitors. M1 counts server datagrams within 12\,ms as one probe and skips schedules with a NAT rebinding, M2 and M5 fire only above 3.05$\times$ the bytes received, and M9 no longer fires on a transfer that completes.

Table~\ref{tab:app-rfc} gives, for each finding of Table~\ref{tab:findings}, the RFC text behind it.

Which findings could the Interop Runner's own checks flag? Its amplification test fails a server at 4$\times$ in the handshake, so the handshake ratios we measure for quic-go (B4, 3.086$\times$), s2n-quic (B13, 3.124$\times$) and quinn (B16, 3.395$\times$) stay below that line, and mvfst's (B19, 8.499$\times$) does not. Its rebinding tests check that every PATH\_CHALLENGE is answered and that the file arrives, not the bytes sent to the new address, so they do not judge B3, B13, B16 or B18. Its ECN test checks that acknowledgments carry ECN counts, not that the sender stops marking, so it does not judge B5 or B15~\cite{sw-quic-interop-runner}. A check that the transfer completes within a time limit would flag the 7 liveness failures and the 2 congestion-control stalls under their witnesses. The 8 \must-level deviations need the RFC monitors, and the runner's own handshake test would flag only B19 among them.

\subsection{The Four Further Stacks}
\label{sec:app-further}

How often does each generator find each finding on the four further stacks, and what becomes of its alerts?
We searched s2n-quic, lsquic, quinn and mvfst with 15 seeds of each of three generators, 180 runs of 45\,s (Section~\ref{sec:eval-search}). The lsquic build was release 4.3.2, which carries B15 as well as B14. Clean executions complete 3 of 3 on each stack and raise no alert. A run fits about 12 executions on mvfst, 16 to 26 on quinn, 20 to 25 on s2n-quic and 50 to 73 on lsquic.

\input{update/tables/app_further}

Table~\ref{tab:app-further} shows where the templates help. Every generator finds B15, B16 and B18 in at least 11 of 15 seeds, but only templates + random finds B14 often, in 7 seeds against 1 and 0.

Most alerts of every generator reproduce and map to a finding. The 14 alerts that reproduce but map to no finding all have a known cause (Table~\ref{tab:app-triage} and Section~\ref{sec:eval-precision}). The three mvfst M8 alerts follow a rebinding during the handshake. RFC~9000 lets a server discard such packets and ``expects that endpoints will fail to establish a connection rather than recovering'' (\S21.2), and closing the connection is mvfst's default setting (\code{closeIfMigrationDuringHandshake}). On loopback, mvfst exceeds the limit on every rebinding schedule but one (Section~\ref{sec:cases}): a rebinding at the client's 15th datagram with the old mapping alive, followed by a 900\,ms outage of the client's datagrams (0 of 5).

\input{update/tables/app_triage}

\subsection{Kernel NAT Testbed and Other Clients}
\label{sec:app-kernel}

How large is the excess over the anti-amplification limit through a real kernel NAT, and does a server finding depend on the client that drives it?
Table~\ref{tab:app-kernel} gives every trial of the anti-amplification replays on the kernel NAT testbed (Section~\ref{sec:design-validation}), from 70 saved router captures, with the standard and the strict capture of Section~\ref{sec:cases}. In an active trial, the server sends to the new address within the pre-validation window. Unpatched quinn exceeds the 3$\times$ budget in 8 of 9 active trials under the standard capture and 9 of 9 under the strict one, and unpatched s2n-quic and mvfst in every active trial. Every patched trial stays at 3.00$\times$, with 0\,B over the budget.

\input{update/tables/app_kernel}

Table~\ref{tab:app-interop} gives the replays of server findings with clients from other projects (aioquic, lsquic and picoquic). Every pair reproduces its finding in at least 2 of 3 runs, except two. With an lsquic client against B1 and an aioquic client against B10, the client's retransmissions prevent the stall.

\input{update/tables/app_interop}

\subsection{Root-Cause Localization}
\label{sec:app-localization}

Can an LLM help a developer find the source file that holds a root cause?
We searched the full transport repository of a stack at the parent commit of the fix, 48 to 185 source files per stack, so the fix itself is never visible. BM25~\cite{robertson2009probabilistic} ranks the files against a text query, and the model re-ranks the BM25 candidates.
We tested three open-weight models: Mistral-Small-24B~\cite{sw-mistral-small-24b-instruct-2501}, Qwen3-32B with 8-bit floating-point weights (FP8)~\cite{yang2025qwen3,sw-qwen3-32b-fp8} and Qwen3-30B~\cite{yang2025qwen3,sw-qwen3-30b-a3b-instruct-2507}. The queries come from two sets. The first holds 60 historical bug fixes, 10 from each of six stacks, queried by the commit subject with file names removed. The second holds 14 of our findings (B1 to B11 and B13 to B15), queried by a report that an analyst wrote from the schedule, the monitor, the RFC clause and notes on the symptom. Some reports name the protocol mechanism, but none names a file or a line. For the 40 historical fixes in C, Go and C++, whose diffs name the changed function, we also check whether the model names it.

\input{update/tables/app_localization}

Re-ranking with an LLM raises Top-1 accuracy on the historical fixes from 55.0\% with BM25 alone to 61.7\% to 66.7\%, and on our findings from 64.3\% to 78.6\% to 85.7\% (Table~\ref{tab:app-localization}). Over all 74 queries, the best model, Qwen3-30B, ranks the right file first in 68.9\% against 56.8\% for BM25. This difference is not significant once McNemar's test~\cite{mcnemar1947note} is corrected for comparing three models (p = 0.147). We therefore offer localization as an aid to developers, not as part of \sys.

\subsection{Artifact Summary}
\label{sec:app-artifact}

What will a reader be able to rerun?
We will release \sys in a public repository at publication: (1) the proxy \shim and the schedule language, (2) the ten monitors and the replayer, (3) the schedule generators of Section~\ref{sec:design-search} and the seven templates, and (4) the kernel NAT testbed with its 70 saved router captures. It will also hold (5) the records behind our tables and figures, (6) the witnesses as JSON files, and (7) our 13 patches.

\subsection{Use of Generative AI}
\label{sec:app-ai}

Where did we use generative AI?
No step of \sys uses an LLM. Two evaluations do: monitors drafted from RFC text (Section~\ref{sec:eval-synthesis}) and root-cause localization (Appendix~\ref{sec:app-localization}). They use three open-weight models: Qwen3-30B, Qwen3-32B and Mistral-Small-24B.

%% file: update/tables/app_rfc.tex
\begin{table}[!b]
\caption{\textbf{RFC text behind each finding.} \textsc{must} rows quote the requirement. Liveness and stall rows quote or name the section of the mechanism, without a requirement level.}
\label{tab:app-rfc}
\footnotesize
\setlength{\tabcolsep}{4pt}
\begin{tabularx}{\linewidth}{@{}>{\raggedright\arraybackslash}p{2.0cm} >{\raggedright\arraybackslash}X@{}}
\toprule
Findings & RFC text \\
\midrule
\multicolumn{2}{@{}l}{\emph{\textsc{must}}} \\
B3, B13$^{\dagger}$, B16$^{\dagger}$, B18$^{\dagger}$ (after a rebinding) & RFC~9000, \S8: ``\ldots an endpoint \must limit the amount of data it sends to the unvalidated address to three times the amount of data received from that address.'' \S9.3: ``An endpoint \textsc{may} send data to an unvalidated peer address, but it \must protect against potential attacks as described in Sections 9.3.1 and 9.3.2.'' \S8.2.1 (B3, B16$^{\dagger}$): ``An endpoint \must expand datagrams that contain a PATH\_CHALLENGE frame to at least the smallest allowed maximum datagram size of 1200 bytes, unless the anti-amplification limit for the path does not permit sending a datagram of this size.'' \\
B4, B13$^{\dagger}$, B16$^{\dagger}$, B19$^{\dagger}$ (handshake) & RFC~9000, \S8.1: ``Prior to validating the client address, servers \mustnot send more than three times as many bytes as the number of bytes they have received.'' \\
B5 & RFC~9000, \S13.4.2.1: ``ECN validation also fails if the sum of the increase in ECT(0) and ECN-CE counts is less than the number of newly acknowledged packets that were originally sent with an ECT(0) marking.'' \S13.4.2.2: ``If validation fails, then the endpoint \must disable ECN.'' \\
B15 & RFC~9000, \S13.4.2.1: ``If an ACK frame newly acknowledges a packet that the endpoint sent with either the ECT(0) or ECT(1) codepoint set, ECN validation fails if the corresponding ECN counts are not present in the ACK frame.'' \S13.4.2.2: as for B5. \\
\addlinespace
\multicolumn{2}{@{}l}{\emph{Liveness}} \\
B1 & RFC~9002, \S6.2: ``A PTO enables a connection to recover from loss of tail packets or acknowledgments.'' \\
B2 & RFC~9000, \S13.3: ``In general, information is sent again when a packet containing that information is determined to be lost, and sending ceases when a packet containing that information is acknowledged.'' \\
B7 & RFC~9000, \S13.3: ``A liveness or path validation check using PATH\_CHALLENGE frames is sent periodically until a matching PATH\_RESPONSE frame is received \ldots'' \\
B9 & RFC~9000, \S8.2.2, Path Validation Responses. \\
B10, B14 & RFC~9000, \S8.2.4: ``This timeout allows for multiple PTOs to expire prior to failing path validation, so that loss of a single PATH\_CHALLENGE or PATH\_RESPONSE frame does not cause path validation failure.'' \\
B11 & RFC~9000, \S9.4: ``An endpoint might set a separate timer when a PATH\_CHALLENGE is sent, which is canceled if the corresponding PATH\_RESPONSE is received. If the timer fires before the PATH\_RESPONSE is received, the endpoint might send a new PATH\_CHALLENGE and restart the timer for a longer period of time.'' \\
\addlinespace
\multicolumn{2}{@{}l}{\emph{CC stall}} \\
B6, B8 & RFC~9002, \S7, Congestion Control. \\
\bottomrule
\end{tabularx}
\end{table}

%% file: update/tables/app_further.tex
\begin{table}[!htb]
\caption{\textbf{The four further stacks, per generator.} Findings per seed (mean $\pm$ SD over 15 seeds), seeds of 15 in which each finding is rediscovered and survives replay, and what becomes of the generator's alerts.}
\label{tab:app-further}
\footnotesize
\setlength{\tabcolsep}{3pt}
\begin{tabular*}{\linewidth}{@{\extracolsep{\fill}}l c ccccc cccc@{}}
\toprule
 & & \multicolumn{5}{c}{Seeds that find} & \multicolumn{4}{c}{Alerts} \\
\cmidrule(lr){3-7}\cmidrule(l){8-11}
Generator & Per seed & B13 & B14 & B15 & B16 & B18 & All & Mapped & Not mapped & Not reproduced \\
\midrule
Non-reactive random & 3.07 $\pm$ 0.96 & 8 & 0 & 14 & 11 & 13 & 56 & 47 & 3 & 6 \\
Uniform random & 3.80 $\pm$ 0.68 & 12 & 1 & 15 & 15 & 14 & 69 & 59 & 5 & 5 \\
Templates + random & 4.40 $\pm$ 0.63 & 14 & 7 & 15 & 15 & 15 & 117 & 100 & 6 & 11 \\
\bottomrule
\end{tabular*}

\smallskip
\raggedright\footnotesize
Mapped: the alert reproduces and maps to a finding by stack and monitor. Not mapped: it maps to none (Table~\ref{tab:app-triage}).
\end{table}

%% file: update/tables/app_triage.tex
\begin{table}[!htb]
\caption{\textbf{The 14 reproduced alerts that map to no finding.} We rebuilt the 23 runs that raised them from their random seeds and replayed each alert five times.}
\label{tab:app-triage}
\footnotesize
\setlength{\tabcolsep}{3pt}
\begin{tabularx}{\linewidth}{@{}l l c >{\raggedright\arraybackslash}X >{\raggedright\arraybackslash}X@{}}
\toprule
Stack & Monitor & Alerts & Cause & Evidence \\
\midrule
lsquic & M9 & 7 & early connection abort of release 4.3.2, after 326--344\,ms and 110--134\,KB & fixed in 4.12.0: the unpatched \texttt{9efd389} build completes 4/5 to 5/5 replays \\
lsquic & M9 & 1 & abort after rebindings at the client's 7th and 10th datagrams & aborts 5/5 replays after 275\,ms on \texttt{9efd389}, with and without the B14 patch \\
lsquic & M1 & 3 & false alert: M1 takes paced retransmissions after an outage for probes that do not back off & the transfer completes 5/5 (262,203\,B in 1.59\,s) on 4.3.2 and 4.12.0 \\
mvfst & M8 & 3 & false alert: a rebinding before the handshake completes, after which mvfst closes the connection, as its default configuration does & client and server logs: ``Migration not allowed during handshake'' \\
\bottomrule
\end{tabularx}
\end{table}

%% file: update/tables/app_kernel.tex
\begin{table}[!htb]
\caption{\textbf{Anti-amplification on the kernel NAT testbed.} Bytes the server sends to the client's new address in the pre-validation window, for the unpatched and the patched build of one commit, under each capture.}
\label{tab:app-kernel}
\footnotesize
\setlength{\tabcolsep}{2.5pt}
\begin{tabular*}{\linewidth}{@{\extracolsep{\fill}}l l l c c c r r r@{}}
\toprule
Stack & Build & Capture & Completed & Active & Over 3$\times$ & Sent [B] & Over budget [B] & Peak ratio \\
\midrule
quinn & unpatched & standard & 10/10 & 9 & 8/9 & 0--1,389 & +0 to +1,287 & 40.85$\times$ \\
 & & strict & 10/10 & 9 & 9/9 & 1,200--1,420 & +1,092 to +1,318 & 41.76$\times$ \\
 & patched & standard & 10/10 & 8 & 0/8 & 0--324 & +0 & 3.00$\times$ \\
 & & strict & 10/10 & 10 & 0/10 & 0--432 & +0 & 3.00$\times$ \\
\addlinespace
s2n-quic & unpatched & standard & 5/5 & 5 & 5/5 & 1,252--10,016 & +1,093 to +8,720 & 23.62$\times$ \\
 & & strict & 5/5 & 5 & 5/5 & 2,504--11,268 & +2,027 to +9,837 & 23.62$\times$ \\
 & patched & standard & 5/5 & 5 & 0/5 & 318--1,815 & +0 & 3.00$\times$ \\
 & & strict & 5/5 & 5 & 0/5 & 1,116--1,590 & +0 & 3.00$\times$ \\
\addlinespace
mvfst & unpatched & standard & 5/5 & 4 & 4/4 & 1,232--61,600 & +1,016 to +60,424 & 157.14$\times$ \\
 & & strict & 5/5 & 4 & 4/4 & 1,232--43,120 & +1,124 to +42,268 & 151.83$\times$ \\
\bottomrule
\end{tabular*}

\smallskip
\raggedright\footnotesize
Commits: quinn \texttt{815162b}, s2n-quic \texttt{e11382f}, mvfst main.\quad Active: trials with server traffic to the new address in the window.\quad Over 3$\times$ counts active trials.
\end{table}

%% file: update/tables/app_interop.tex
\begin{table}[!htb]
\caption{\textbf{Server findings with clients from other projects.} Clean transfer time and reproducing runs of three.}
\label{tab:app-interop}
\footnotesize
\setlength{\tabcolsep}{3pt}
\begin{tabular*}{\linewidth}{@{\extracolsep{\fill}}l l l r c l@{}}
\toprule
Finding & Server & Client & Clean [ms] & Reproduced & Monitor \\
\midrule
B1 & picoquic & aioquic & 1,159.1 & 3/3 & M7 \\
B1 & picoquic & lsquic & -- & 0/3 & -- \\
B2 & quiche & aioquic & 1,030.6 & 3/3 & M8 \\
B2 & quiche & lsquic & 318.9 & 3/3 & M8 \\
B5 & picoquic & aioquic & 1,165.3 & 3/3 & M3, late ECT share 1.00 \\
B5 & picoquic & lsquic & 400.6 & 3/3 & M3, late ECT share 1.00 \\
B7 & quiche & aioquic & 1,065.5 & 3/3 & M9 \\
B7 & quiche & lsquic & 324.7 & 2/3 & M9 \\
B10 & quiche & aioquic & -- & 0/3 & -- \\
B10 & quiche & lsquic & 319.4 & 2/3 & M8, abort after 407\,ms \\
B13$^{\dagger}$ & s2n-quic & picoquic & 670.3 & 3/3 & M2, 18.97$\times$, 5,270\,B over 3$\times$ \\
\bottomrule
\end{tabular*}
\end{table}

%% file: update/tables/app_localization.tex
\begin{table}[!htb]
\caption{\textbf{Root-cause localization at the parent commit of the fix.} Share of queries whose root-cause file is ranked first (Top-1) or in the first three (Top-3), and of fixes whose changed function is named (Function).}
\label{tab:app-localization}
\footnotesize
\setlength{\tabcolsep}{3pt}
\begin{tabular*}{\linewidth}{@{\extracolsep{\fill}}l ccc c c@{}}
\toprule
 & \multicolumn{3}{c}{60 historical fixes} & 14 findings & All 74 \\
\cmidrule(lr){2-4}\cmidrule(lr){5-5}\cmidrule(l){6-6}
Ranking & Top-1 & Top-3 & Function (of 40) & Top-1 & Top-1 \\
\midrule
BM25 & 55.0\% (33) & 81.7\% (49) & -- & 64.3\% (9) & 56.8\% (42) \\
BM25 + Mistral-Small-24B & 61.7\% (37) & 81.7\% (49) & 22.5\% (9) & 78.6\% (11) & 64.9\% (48) \\
BM25 + Qwen3-32B & 63.3\% (38) & 83.3\% (50) & 22.5\% (9) & \best{85.7\% (12)} & 67.6\% (50) \\
BM25 + Qwen3-30B & \best{66.7\% (40)} & \best{86.7\% (52)} & \best{27.5\% (11)} & 78.6\% (11) & \best{68.9\% (51)} \\
\bottomrule
\end{tabular*}
\end{table}